\documentclass[conference]{IEEEtran}
\IEEEoverridecommandlockouts
\usepackage[comma, sort&compress,square,numbers]{natbib}
\usepackage{hyperref}
\usepackage{amsmath,amssymb,amsfonts}
\usepackage{algorithmic}
\usepackage{graphicx}
\usepackage{textcomp}
\usepackage{xcolor}
\usepackage{soul}
\usepackage{booktabs}
\usepackage{multirow}
\usepackage{xspace}
\usepackage{url}

\def\BibTeX{{\rm B\kern-.05em{\sc i\kern-.025em b}\kern-.08em
    T\kern-.1667em\lower.7ex\hbox{E}\kern-.125emX}}
\begin{document}

\newcommand{\missingref}{\hl{[REF]}\xspace}
\newcommand{\missingnum}{\hl{[XX]}}

\title{Towards Fine-Grained Scalable Video Compression
}

\author{\IEEEauthorblockN{Siyue Teng, Ge Gao, Fan Zhang, and David Bull}
\IEEEauthorblockA{\textit{Visual Information Laboratory, University of Bristol}, Bristol, BS1 5DD, United Kingdom\\
\{siyue.teng, ge1.gao, fan.zhang, dave.bull\}@bristol.ac.uk}}

\maketitle

\begin{abstract}
Scalable video coding encodes a video once and lets each receiver decode, from a subset of the same bitstream, the quality that matches its bandwidth. However, existing neural scalable video coding methods usually rely on a small number of predefined layers or stages, resulting in sparse reconstruction points and a limited quality range. When the desired reconstruction quality falls outside this scalable range, additional layers must be trained or independently encoded bitstreams are still required, which weakens the main advantage of scalable coding. In this paper, we propose a fine-grained quality-scalable neural video codec with a wide operating range.
Building on an invertible video codec, we reformulate its entropy-coded latent grid as a prefix-decodable representation, in which every cumulative group of latent channels forms a valid reconstruction point and each additional group refines the quality. To make the intermediate prefixes reliable, we introduce a schedule-aware Matryoshka-style rate--distortion objective that jointly optimizes sampled prefixes during training.
Experiments on the UVG dataset show that a single bitstream can provide fine-grained decoding points covering over 20~dB in PSNR with smooth prefix-wise rate--distortion behavior. Compared with JSVM and SHM, the proposed method saves 30.0\% and 12.8\% BD-rate in terms of PSNR and 61.7\% and 45.7\% in terms of MS-SSIM.
\end{abstract}


\section{Introduction}

Scalability is an important functionality for video compression, allowing a single bitstream to be decoded from partial subsets and refined when more bits are available. By encoding the source once and extracting lower-rate subsets from the stream, scalable coding reduces the need to store, transmit, or transcode multiple independently encoded versions of content~\cite{sun2007overview}. This property is useful for adaptive streaming, multicast delivery, heterogeneous devices, video conferencing, etc., where receivers may have different bandwidth, display, and quality requirements~\cite{lao2005scalable,zhang2022caching}. A wide quality range is particularly relevant in high-fidelity workflows such as archiving and post-production, where a low-rate prefix can serve as a fast preview and the same bitstream later delivers high-fidelity quality.

Learned image and video compression have explored such flexibility along several directions. Variable-rate codecs \cite{gao2026advances} control the rate--distortion trade-off through quality-dependent parameters~\cite{chen2020variable}, conditioning signals~\cite{choi2019variable,song2021variable}, quantization scales~\cite{tong2023qvrf,kamisli2024variable}, or gain units~\cite{cui2021asymmetric}, allowing a single pretrained model to support multiple bitrates. Slimmable codecs instead use width-adjustable subnetworks, channel-wise gating, or related latent modulation for multi-rate and multi-complexity decoding~\cite{yang2021slimmable,yin2022universal,liu2022slimmable}. However, these approaches mainly address rate control or model adaptability, rather than ensuring that each prefix in a single embedded bitstream can be decoded into a valid and progressively refined reconstruction. 

Layered scalability is commonly achieved through a base layer and one or more enhancement layers. Conventional scalable video codecs use this structure to refine temporal resolution, spatial resolution, or reconstruction quality~\cite{schwarz2007overview,boyce2015overview}. Finer quality granularity has also been pursued, e.g., bit-plane coding in MPEG-4 fine granularity scalability (FGS)~\cite{li2001fgs} and medium-grain scalability (MGS) in H.264/SVC~\cite{schwarz2007overview}, typically at the expense of coding efficiency. Recent neural scalable video codecs adopt related layer-wise or staged designs for spatial scalability~\cite{lssvc,lu2024deep}, machine-vision-oriented coding~\cite{deepsvc}, and implicit neural video representations~\cite{snerv,qsnerv}. These methods enable valid partial decoding, but their reconstruction points are typically defined by a small set of tailored layers or stages. As a result, they provide only sparse scalability within a range fixed by the predefined layers, beyond which additional models or bitstreams are required.

Progressive learned image codecs provide a more fine-grained alternative, where representations are organized into finer nested units, such as residuals~\cite{toderici2017full}, quantization or latent units~\cite{plonq}, trit-planes~\cite{dpict,ctc}, or rearranged feature channels~\cite{deepfgs}. However, such dense prefix-wise quality scalability remains less explored for learned video transform codecs, where the scalable units are cumulative prefixes of an entropy-coded video latent representation rather than explicitly constructed layers or image-domain coding units. Unlike progressive image codecs such as DeepFGS~\cite{deepfgs}, which rearrange the feature channels of a single image, our prefixes refine a video latent grid that is decoded with a spatio-temporal conditioning field transmitted once and shared by all prefixes.

InnVC~\cite{innvc}, an invertible video codec designed for high-fidelity compression, provides a suitable starting point for fine-grained scalable video compression over a wide quality range for two reasons. First, its invertible latent grid preserves information before quantization, enabling the codec to operate from low-rate reconstruction to high-fidelity regimes. Second, the latent grid is organized along the channel dimension and trained with scheduled masking, which encourages information to concentrate in earlier channel groups. These properties make it possible to expose cumulative latent prefixes as scalable reconstruction points. However, converting such latent ordering into reliable scalable decoding still requires explicit prefix-aware optimization and a prefix-decodable bitstream organization.

\begin{figure*}[t]
  \centering
  \includegraphics[width=\linewidth]{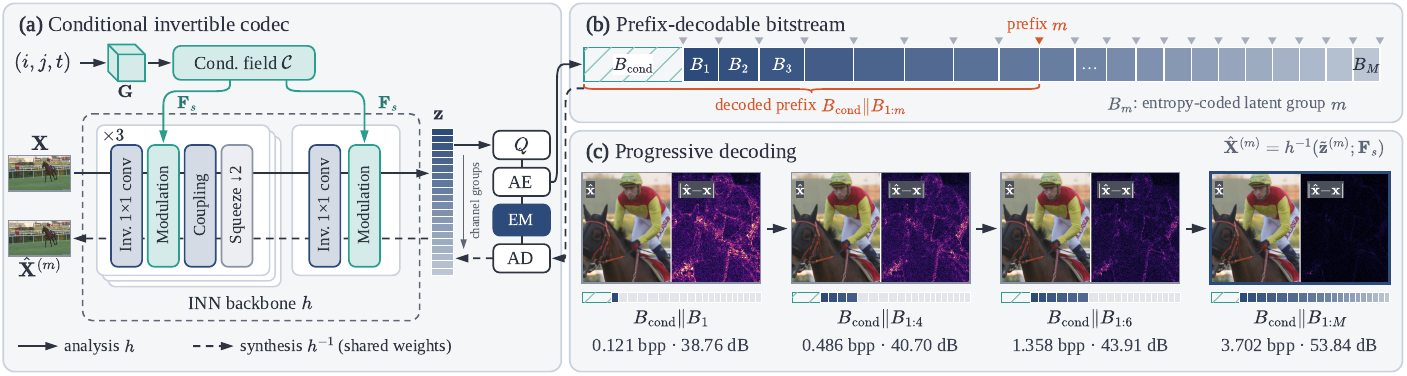}
  \caption{\textbf{Method overview}. (a) The invertible network $h$, conditioned on $\mathbf{F}_s$, maps $\mathbf{X}$ to a latent grid $z$ of ordered channel groups, which are quantized and entropy-coded. (b) The bitstream $B_{\mathrm{cond}}\Vert B_1\Vert\cdots\Vert B_M$ is decodable after any $B_m$ (segment lengths illustrative). (c) Zero-filling the undecoded groups gives $\tilde{z}^{(m)}$ and $\hat{\mathbf{X}}^{(m)}$; tiles show a crop of a decoded frame $\hat{\mathbf{x}}$ of Jockey and its error $|\hat{\mathbf{x}}-\mathbf{x}|$ ($12\times$) with sequence-average bpp and PSNR.}
  \label{Fig:overview}
\end{figure*}

In this paper, we address this by reformulating the invertible latent grid as a prefix-decodable scalable representation. The bitstream is organized into a shared base component followed by cumulative latent enhancement groups, so that each prefix defines a valid reconstruction point. To make these intermediate prefixes reliable, we introduce a novel schedule-aware Matryoshka-style rate--distortion objective that samples multiple active prefixes during training and jointly optimizes their reconstructions. This aligns training with progressive inference: early channel groups are encouraged to recover essential reconstruction information, while later groups progressively refine visual details. As a result, the proposed codec provides fine-grained quality scalability from a single bitstream, exposes many latent-prefix operating points, and reaches high-fidelity reconstruction when the full prefix is decoded. 

Our main contributions are as follows:
\begin{itemize}
\item A prefix-decodable organization of an invertible latent grid, in which cumulative channel groups of a single entropy-coded bitstream form fine-grained decoding points.
\item A schedule-aware Matryoshka-style rate--distortion objective that supervises randomly sampled prefixes within the currently active channel groups at moderate training cost.
\item An evaluation against full-range and segmented conventional scalable codecs and our non-scalable baseline InnVC, showing that dense prefix scalability comes at a moderate rate cost relative to InnVC and with clear gains over the scalable anchors at high rates.
\end{itemize}

\section{Methodology}

\subsection{Overview}

The proposed fine-grained progressive video coding method is built upon InnVC~\cite{innvc}, an invertible neural video codec for high-fidelity video compression. As shown in Fig.~\ref{Fig:overview}, given an input video $\mathbf{X}$, the baseline codec first generates conditioning features $\mathbf{F}_s$ as a spatio-temporal representation prior. Conditioned on $\mathbf{F}_s$, an invertible neural network $h$ transforms the video signal into an entropy-coded latent grid $z$. The video is reconstructed by the inverse transform 
\[
\hat{\mathbf{X}} = h^{-1}(\hat{z}; \mathbf{F}_s),
\]
where $\hat{z}$ denotes the quantized latent grid. Although scheduled masking encourages information to concentrate in earlier latent channels, the original codec is optimized primarily for full-latent decoding. Directly truncating the latent grid therefore introduces a mismatch between training and inference, and may produce unstable intermediate reconstructions. We address this by organizing the latent grid into prefix-decodable channel groups and explicitly optimizing sampled prefixes during training.

\subsection{Prefix-Decodable Latent Organization}
We first partition the $C$-dimensional quantized invertible latent grid $\hat{z} \in \mathbb{R}^{C \times H' \times W'}$ into $M$ ordered channel groups:
\[
\hat{z} =
[\hat{z}^{(1)}, \hat{z}^{(2)}, \ldots, \hat{z}^{(M)}],
\]
where the groups may contain different numbers of channels, depending on the desired scalability granularity. Scheduled masking in InnVC~\cite{innvc} encourages a compression-friendly energy ordering, so earlier groups serve as lower-rate base information and later groups as enhancement. The prefix at index $m$ contains the first $m$ channel groups: $\hat{z}_{\leq m} = [\hat{z}^{(1)}, \ldots, \hat{z}^{(m)}]$.
Given a received prefix, reconstruction is obtained by decoding the available latent groups while assigning default values to the unreceived enhancement groups. Specifically, for the $m$-th prefix, we define the padded latent grid as
\[
\tilde{z}^{(m)} =
[\hat{z}^{(1)}, \ldots, \hat{z}^{(m)}, \mathbf{0}^{(m+1)}, \ldots, \mathbf{0}^{(M)}],
\]
where $\mathbf{0}^{(i)}$ denotes the default value assigned to the unreceived group $\hat{z}^{(i)}$; zeros are used because scheduled masking likewise zeroes inactive groups during training. The corresponding prefix reconstruction is then given by $\hat{\mathbf{X}}^{(m)} = h^{-1}(\tilde{z}^{(m)}; \mathbf{F}_s)$.
In this way, each cumulative prefix defines a valid rate--distortion operating point, and the full reconstruction is recovered when all latent groups are decoded, i.e., $\hat{\mathbf{X}} = h^{-1}(\hat{z}_{\leq M}; \mathbf{F}_s)=h^{-1}(\hat{z};\mathbf{F}_s)$. The resulting bitstream is organized consistently with this prefix structure:
\[
B = B_{\mathrm{cond}} \Vert B_1 \Vert B_2 \Vert \cdots \Vert B_M,
\]

where $B_{\mathrm{cond}}$ contains the conditioning representation and shared side information, and $B_m$ stores the entropy-coded latent group $\hat{z}^{(m)}$. Decoding the first $m$ latent groups gives the cumulative rate
\[
R_m = R_{\mathrm{cond}} + \sum_{i=1}^{m} R_i,
\]
and the corresponding rate is $\mathrm{bpp}_m = R_m / (THW)$ for $T$ frames of $H \times W$ pixels. Because the channel-autoregressive entropy model conditions each group only on previously decoded groups, the prefix $B_{\mathrm{cond}}, B_1, \ldots, B_m$ can be decoded without any later segment. Since every prefix contains $B_{\mathrm{cond}}$, $R_{\mathrm{cond}}$ lower-bounds the rate of all operating points.

\subsection{Schedule-Aware Matryoshka Prefix Training}
A prefix-decodable bitstream alone cannot guarantee that each intermediate prefix yields a meaningful reconstruction. To align training with scalable inference, we introduce a schedule-aware Matryoshka-style prefix objective~\cite{kusupati2022matryoshka}. Let $M_t$ denote the maximum latent group activated by the scheduled masking at iteration $t$, and define the candidate prefix set as
\[
\mathcal{P}_t = \{m \in \mathcal{P} \mid m < M_t\},
\]
where $\mathcal{P} \subseteq \{1,\ldots,M\}$ is a predefined set of group-prefix sizes; in our experiments $\mathcal{P}$ contains 9--13 of the $M=20$ prefixes, up to group 16. Prefixes longer than $M_t$ are excluded because the groups beyond $M_t$ are masked to zero at iteration $t$, so they would merely duplicate $\hat{\mathbf{X}}^{(M_t)}$. Following the Matryoshka principle, each supervised prefix is treated as a stand-alone decodable representation: smaller prefixes are encouraged to preserve global but coarser information, while larger prefixes progressively refine the reconstruction with additional details. At each iteration, we supervise $\mathcal{S}_t = \{M_t\} \cup \mathcal{S}'_t$, where $\mathcal{S}'_t$ contains two prefixes drawn uniformly at random without replacement from $\mathcal{P}_t$ (or all of $\mathcal{P}_t$ if it has fewer than two). The training objective is
\[
\mathcal{L}_t =
R(\hat{z}_{\leq M_t})
+
\lambda \sum_{m \in \mathcal{S}_t}
\alpha_m D(\mathbf{X},\hat{\mathbf{X}}^{(m)}),
\]
where $D(\cdot,\cdot)$ denotes the reconstruction distortion, $R(\hat{z}_{\leq M_t})$ is the estimated rate of the active latent groups, and $\alpha_m$ weights the prefixes: $\alpha_{M_t}=1$ and $\alpha_m=0.5$ for $m \in \mathcal{S}'_t$. This stochastic prefix supervision approximates full multi-prefix optimization with moderate overhead, while ensuring that the optimized representations are always ordered group prefixes rather than arbitrary channel subsets.

\begin{figure}[t]
  \centering
  \includegraphics[width=\linewidth]{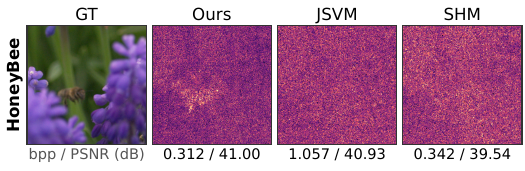}
  \caption{\textbf{Visual comparison} on HoneyBee from the UVG dataset (frame 300). Left to right: ground-truth crop and the absolute RGB residuals of ours, JSVM and SHM on a shared color scale (brighter = larger error). Labels give the sequence-average bpp / PSNR (dB).}
  \label{Fig:visual}
\end{figure}

\section{Experiments}

\subsection{Implementation Details}

We implement the proposed method on top of the invertible neural video compression framework~\cite{innvc}. The model consists of an implicit conditioning field and an invertible latent transform. The conditioning features $\mathbf{F}_s$ are shared across all scalable prefixes, while the invertible latent grid is divided into ordered channel groups for progressive decoding. The full latent grid contains $C=256$ channels. In our implementation, the latent channels are split into $M=20$ groups: the first five groups contain 1, 1, 2, 4, and 8 channels, and the remaining 240 channels form 15 groups of 16 channels each. The small early groups provide dense operating points at low rates. The grouping can be customized to provide different scalability granularities. Finer grouping enables denser scalability, at the cost of additional sequential entropy decoding steps due to the autoregressive entropy model.

One model is trained for each video and rate setting following the optimization strategy of InnVC~\cite{innvc}. The same patch sampling strategy, optimizer, and reconstruction loss are used for both the baseline and our scalable variant.

\subsection{Experimental Settings}

We evaluate our method on the commonly used 1080p subset of the UVG dataset~\cite{mercat2020uvg}, which contains \textit{seven} video sequences with 300--600 frames each. For our method, every cumulative latent prefix of the bitstream is decoded separately and yields one operating point.

To assess fine-grained scalable coding performance, we compare against two conventional scalable video coding anchors: JSVM 9.19.15~\cite{schwarz2007overview,jsvm91915}, the reference software for H.264/SVC, and SHM 12.4~\cite{boyce2015overview,shm124}, the reference software for HEVC/SHVC. Both anchors are configured to generate one full-range quality-scalable bitstream (JSVM CGS and SHM SNR), with layer QPs $[7,14,23,33,42]$. We further build segmented anchors, which cover the rate range with several bitstreams of four layers each ($\Delta\mathrm{QP}=3$; JSVM MGS and SHM SNR), giving denser operating points at the cost of more bitstreams. In this paper, we focus on the comparison with conventional scalable video codecs as many existing neural scalable anchors provide only a small number of scalable layers, or operate mainly in a limited low-bitrate range, which makes them not directly comparable. We also compare with the non-scalable InnVC~\cite{innvc}, which requires one bitstream per rate, to quantify the cost of scalability. Rate-distortion performance is evaluated using BD-rate~\cite{bdrate} under both PSNR and MS-SSIM~\cite{msssim} across scalable decoding points. We also report coding complexity, including encoding time and decoding throughput in frames per second (FPS).

\subsection{Results Analysis}

\begin{figure}[t]
  \centering
  \includegraphics[width=\linewidth]{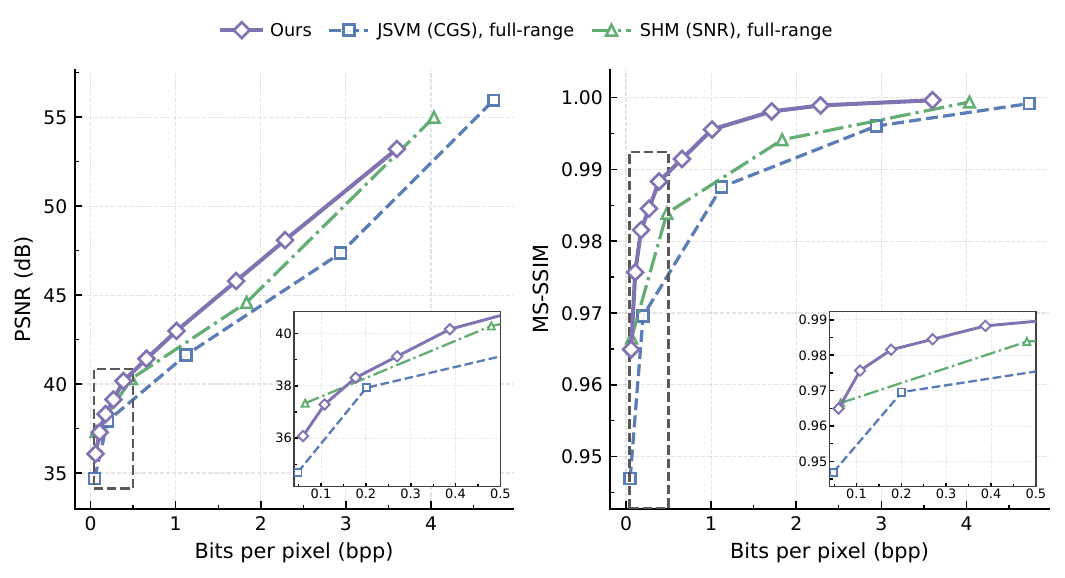}
  \caption{\textbf{Average RD curves on UVG}. Our points are cumulative latent prefixes, and anchor points are the scalable layers of the full-range bitstreams. Insets zoom into low rates.}
  \label{Fig:rd}
\end{figure}

Fig.~\ref{Fig:rd} shows the rate--distortion curves of our method and the scalable coding anchors. Over the full rate range, our method achieves BD-rate savings of 30.0\% and 12.8\% in PSNR (61.7\% and 45.7\% in MS-SSIM) relative to JSVM and SHM. The gains are largest at high rates, consistent with InnVC’s high-fidelity design and its ability to preserve fine details, while SHM remains more efficient in PSNR at the lowest rates. This is partly because every prefix of ours carries $B_{\mathrm{cond}}$, which lower-bounds its rate, whereas the base layers of the anchors can be made very small. A smaller $\lambda$ improves our performance at low rates but limits the highest quality that the full bitstream can reach, so $\lambda$ can be adjusted to the quality range required by the target application. Part of the high-rate gain also reflects a known limitation of conventional scalable codecs at very low QPs, where inter-layer prediction brings little benefit and each enhancement layer adds signaling overhead. Fig.~\ref{Fig:visual} compares the residuals on HoneyBee: ours matches the PSNR of JSVM at less than one third of its rate and is 1.5~dB above SHM at a lower rate. The residuals also differ in structure: our error concentrates on the fast-moving bee, while the static flowers and background are reconstructed with lower error than in both anchors, whose noise-like error spreads over the whole crop.

Table~\ref{tab:performance} summarizes the BD-rate, encoding time, and decoding speed, including those of the segmented anchors. The decoding speed of the anchors drops as more enhancement layers are decoded, whereas ours drops far less (33.3 to 16.0~FPS, compared with 39.5 to 2.7~FPS for SHM), since only the entropy decoding grows with the prefix length while the reconstruction cost is fixed. The anchors are decoded with single-threaded CPU reference software on an Intel i7-12700, our decoder runs on one NVIDIA RTX 3090 GPU with \texttt{torch.compile}.

\begin{figure}[t]
  \centering
  \includegraphics[width=\linewidth]{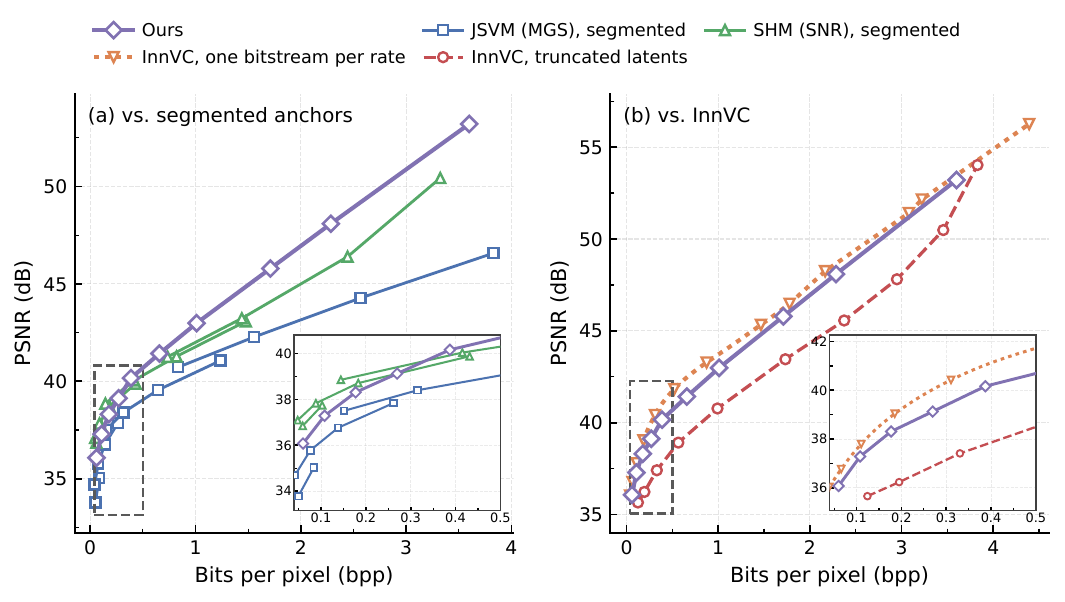}
  \caption{\textbf{Ablation study} on UVG (PSNR). (a) Ours vs.\ segmented anchors with several four-layer bitstreams. (b) Ours vs.\ the non-scalable InnVC (one bitstream per rate) and InnVC with naively truncated latents. }
  \label{Fig:ablation}
\end{figure}

\begin{table}[t]
\centering
\caption{Comparison on UVG. BD-rate of ours relative to each anchor (negative values indicate rate savings). Encoding time is averaged per bitstream, and decoding speed is given at the lowest / highest operating point, including entropy decoding.}
\label{tab:performance}
\footnotesize
\setlength{\tabcolsep}{4pt}
\begin{tabular}{lrrrr}
\toprule
 & & & \multicolumn{2}{c}{BD-rate} \\
\cmidrule(lr){4-5}
 & Enc.\ time (h) & Dec.\ speed (FPS) & PSNR & MS-SSIM \\
\midrule
\multicolumn{5}{l}{\textit{Full-range anchors}} \\
\quad JSVM & 8.2 & 24.0 / 5.0 & $-30.0\%$ & $-61.7\%$ \\
\quad SHM & 35.3 & 39.5 / 2.7 & $-12.8\%$ & $-45.7\%$ \\
\midrule
\multicolumn{5}{l}{\textit{Segmented anchors}} \\
\quad JSVM & 5.8 & 9.9 / 2.0 & $-41.8\%$ & $-74.0\%$ \\
\quad SHM & 37.9 & 30.5 / 1.8 & $-6.3\%$ & $-58.0\%$ \\
\midrule
Ours & 18.2 & 33.3 / 16.0 & -- & -- \\
\bottomrule
\end{tabular}
\end{table}

\subsection{Ablation Study}

Fig.~\ref{Fig:ablation} (a) compares our method with the segmented anchors. Segmenting makes the anchor points denser but does not noticeably improve their RD efficiency ($+13.0\%$ and $-3.5\%$ BD-rate in PSNR relative to the full-range JSVM and SHM), whereas our cumulative prefixes already provide dense operating points within one bitstream. Fig.~\ref{Fig:ablation} (b) compares our method with the non-scalable InnVC, which needs one bitstream per rate, and with a naive truncation baseline built from the original InnVC model. On average, our method is 0.65~dB (BD-PSNR) below the non-scalable InnVC, which quantifies the cost of scalability. For the truncation baseline, we cut the InnVC bitstream after the first $m$ latent groups, decode it with the remaining channels filled with zeros, and count all bits of the truncated bitstream.

Naive truncation lies 2.3~dB below our curve and approaches the InnVC curve only when almost the full bitstream is decoded, since InnVC is optimized for full-latent reconstruction rather than prefix decoding. In contrast, our prefix-aware training directly supervises sampled prefixes and thus improves the quality of intermediate prefixes.

\section{Conclusion}

We propose a fine-grained quality-scalable neural video codec based on invertible latents. By grouping entropy-coded latents into prefix-decodable channel groups and optimizing sampled prefixes with a schedule-aware Matryoshka-style objective, our method lets one bitstream support many reconstruction points across a wide bitrate range. On UVG, a single bitstream spans more than 20~dB in PSNR, and our codec saves 30.0\% and 12.8\% BD-rate in PSNR over JSVM and SHM, with a decoding speed that drops far less with the prefix than that of the anchors. Future work includes a scalable $B_{\mathrm{cond}}$ and spatial/temporal scalability.

\clearpage

\small
\bibliographystyle{ieeetr}
\bibliography{egbib}

\end{document}